\documentclass[10pt,conference]{IEEEtran}
\IEEEoverridecommandlockouts
\usepackage{cite}
\usepackage{amsmath,amssymb,amsfonts}
\usepackage{algorithmic}
\usepackage{graphicx}
\usepackage{textcomp}
\usepackage{xcolor}
\usepackage{braket}
\usepackage{caption}
\def\BibTeX{{\rm B\kern-.05em{\sc i\kern-.025em b}\kern-.08em
    T\kern-.1667em\lower.7ex\hbox{E}\kern-.125emX}}
\begin{document}

\bstctlcite{IEEEexample:BSTcontrol}

\makeatletter
\newcommand{\linebreakand}{%
  \end{@IEEEauthorhalign}
  \hfill\mbox{}\par
  \mbox{}\hfill\begin{@IEEEauthorhalign}
}
\makeatother

\title{A Cycle-Level Simulator for FTQC Architecture Exploration
\thanks{This work was supported by MEXT Q-LEAP (Grant Numbers JPMXS0120319794, JPMXS0118068682),
 JST (Grant Number JPMJPF2014),
 JST Moonshot R\&D (Grant Numbers JPMJMS256F, JPMJMS256E),
 and JST CREST (Grant Numbers JPMJCR23I4, JPMJCR24I4, JPMJCR25I4).
 }
}

\author{
\IEEEauthorblockN{Takefumi Miyoshi}
\IEEEauthorblockA{
\textit{QuEL, Inc.}, \textit{QIQB Osaka Univ.}, \textit{e-trees.Japan, Inc.}, \\
Hachioji / Toyonaka, Japan\\
miyoshi@\{quel-inc.com, e-trees.jp\}
}
\and
\IEEEauthorblockN{Toru Kawakubo}
\IEEEauthorblockA{
\textit{QunaSys, Inc.}\\
Bunkyo-ku, Japan\\
kawakubo@qunasys.com
}
\and
\IEEEauthorblockN{Toshi Sumida}
\IEEEauthorblockA{
\textit{QuEL, Inc.}\\
Hachioji, Japan\\
sumida@quel-inc.com
}
\linebreakand
\and
\IEEEauthorblockN{Ryosuke Imai}
\IEEEauthorblockA{
\textit{QuEL, Inc.}\\
Hachioji, Japan\\
imai@quel-inc.com
}
\and
\IEEEauthorblockN{Ryutaro Ohira}
\IEEEauthorblockA{
\textit{QuEL, Inc.}\\
Hachioji, Japan\\
ohira@quel-inc.com
}
\and
\IEEEauthorblockN{Yasuo Ozu}
\IEEEauthorblockA{
\textit{QunaSys, Inc.}\\
Bunkyo-ku, Japan\\
ozu@qunasys.com
}
\and
\IEEEauthorblockN{Yasunari Suzuki}
\IEEEauthorblockA{
\textit{RIKEN RQC}\\
Wako, Japan\\
yasunari.suzuki@riken.jp
}
}

\maketitle

\begin{abstract}

Fault-tolerant quantum computing (FTQC) requires coordinated control,
communication, error decoding, and runtime processing.
This paper presents a cycle-level simulator for exploring FTQC system architectures.
The simulator models these functions as reusable components with configurable timing behavior,
while separating workloads from system configurations.
It also supports runtime feedback synchronization and execution tracing.
Case studies demonstrate that the simulator captures packet queueing
under different network bandwidths
and the relationship between syndrome measurement intervals, decoder processing delays,
and feedback latency.
The proposed framework provides a basis for identifying system-level bottlenecks
and exploring architectural trade-offs in FTQC systems.

\end{abstract}


\section{Introduction}

Fault-tolerant quantum computing (FTQC) based on quantum error correction
is regarded as a key approach toward practical large-scale quantum computation
\cite{10.1063/1.1499754, PhysRevA.86.032324, Acharya2025}.
An FTQC system requires several classical processing functions,
including the control and measurement of physical qubits,
quantum error correction based on measurement results,
and runtime processing that coordinates these functions to execute logical quantum programs.

As the number of physical qubits increases,
these functions are likely to be distributed across multiple processing units
rather than tightly integrated into a single device.
Consequently,
system performance depends not only on the performance of
individual functions but also on how they are partitioned,
interconnected, and coordinated. This makes FTQC system design
an architectural design-space exploration problem, in which
alternative organizations and resource configurations need to be
evaluated before implementation.
Such design-space exploration is widely supported in classical computer architecture
by configurable simulation frameworks\cite{10.1145/2024716.2024718}.

Previous studies have investigated quantum-control
microarchitectures\cite{10.1145/3123939.3123952, 8675197},
scalable quantum control processors\cite{10.1145/3470496.3527417},
quantum-classical interface scalability\cite{10.1145/3579371.3589036},
and integrated FTQC architectures such as Q3DE\cite{10.1109/MICRO56248.2022.00079}.
Existing tools also address different levels of abstraction: Stim focuses on efficient
stabilizer-circuit simulation\cite{Gidney2021stimfaststabilizer},
while Quration provides a toolchain for FTQC workload compilation and resource estimation\cite{quration}.

These studies provide important models and architectural insights,
but they primarily target particular subsystems, architectures, or abstraction levels.
There remains a need for a framework that enables joint exploration of functional partitioning,
communication structure, and resource allocation across multiple classical subsystems at cycle-level resolution.
Therefore, this paper proposes a cycle-level simulator for exploring the system architecture of distributed FTQC systems.
The simulator represents processing functions as components, communication between them as channels,
and exchanged information as transactions.
Its objective is not to reproduce detailed quantum-state evolution or electrical waveforms,
but to capture the timing, communication, and data dependencies that determine system-level execution behavior.
The system architecture and workload descriptions are separated
so that a common workload can be evaluated under different architectural configurations.

The proposed framework is implemented using configurable component models and a common cycle-level simulation runtime.
A case study demonstrates a simplified FTQC execution flow
involving measurement processing, error decoding, and runtime feedback synchronization.
Additional evaluations demonstrate that the simulator captures packet queueing behavior
under different network bandwidths and the relationship among syndrome measurement intervals,
decoder processing delays, and feedback latency for different decoder architectures.
These case studies illustrate the simulator's capability
to capture system-level timing behavior relevant to FTQC architecture exploration.

The main contributions of this work are:
(1) the design and implementation of a modular cycle-level simulation framework for FTQC architectures,
supporting configurable processing and communication components with explicit timing and data dependencies;
and
(2) case studies demonstrating cycle-level execution and the observation of communication and
decoding behavior under different architectural configurations.

The remainder of this paper is organized as follows.
Section II discusses architectural considerations for FTQC systems.
Section III describes the architecture and execution model of the proposed simulator.
Section IV presents case studies demonstrating cycle-level execution and system-level timing behavior.
Section V discusses the limitations of the current implementation and future directions.
Finally, Section VI concludes the paper.

\section{Architectural Considerations}

FTQC systems coordinate physical-qubit control, measurement processing, QEC decoding, and runtime processing. These functions may be assigned to different processing units, and the boundary between static compilation and runtime processing is architecture dependent, as illustrated in Fig. \ref{fig:ftqc_function}. Consequently, both timing dependencies and communication and resource constraints must be considered when comparing system architectures.

\begin{figure}[tb]
  \centering
  \includegraphics[width=\columnwidth]{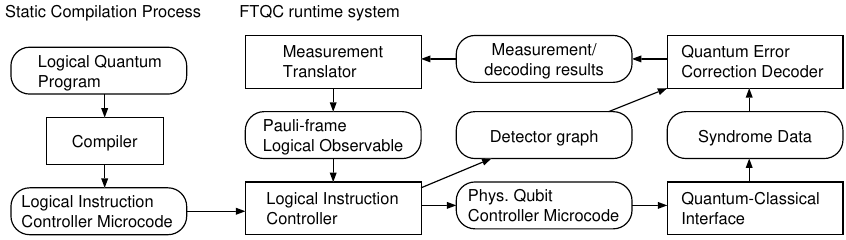}
  \caption{Representative functional organization of an FTQC system.
  Functional boundaries, including the division between static compilation
  and runtime processing, are architecture dependent.}
  \label{fig:ftqc_function}
\end{figure}

\subsection{Timing and Data Dependencies}

FTQC execution has two distinct timing regimes. In steady-state QEC, syndrome extraction, data transfer, decoding, and Pauli-frame updates can be pipelined across successive code cycles, as shown in Fig. \ref{fig:ftqc_exec_model}(a). Decoding latency may exceed the code cycle provided that sufficient throughput is maintained \cite{PRXQuantum.4.040344, das2020scalabledecodermicroarchitecturefaulttolerant, Barber2025, Ziad2025}.
In contrast, non-Clifford operations can require feed-forward from a logical measurement to a conditional Clifford correction, as shown in Fig. \ref{fig:ftqc_exec_model}(b). In this case, measurement, decoding, runtime processing, and instruction issue form a latency-critical dependency \cite{Kurman2026controllerdecoder, chen2026realtimequantumerrorcorrection}.

These two regimes require an architecture model to distinguish processing latency from throughput and to represent pipelining, synchronization, and data-dependent control flow. The model must also capture how the placement of processing functions and the degree of parallelism affect these timing relationships.

\begin{figure}[tb]
  \begin{center}
  \includegraphics[width=\columnwidth]{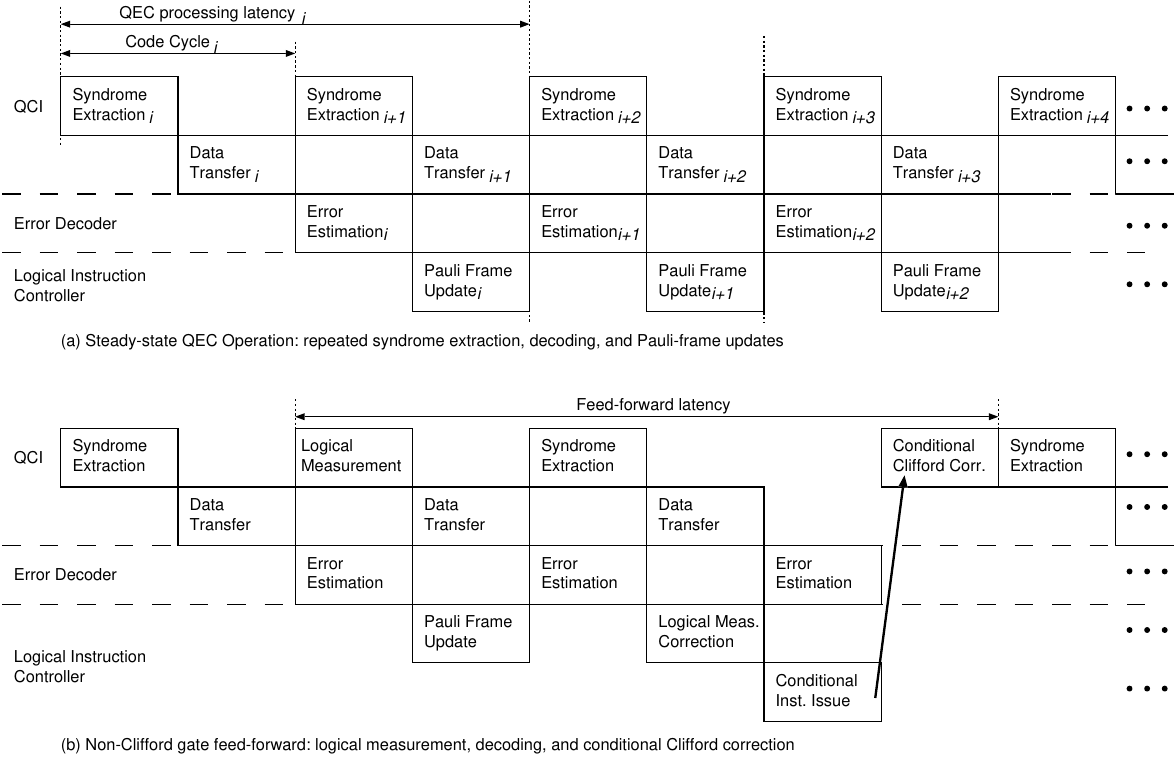}
  \end{center}
  \caption{Timing relationships in FTQC execution.
 (a) Steady-state QEC operation with pipelined syndrome extraction, decoding, and Pauli-frame updates.
 (b) Non-Clifford gate feed-forward with a latency-critical dependency from logical measurement
 to conditional Clifford correction.}
  \label{fig:ftqc_exec_model}
\end{figure}

\subsection{Communication and Resource Constraints}

When FTQC functions are distributed, communication becomes part of the execution path. Measurement data, decoder outputs, and control instructions must be transferred among processing units. Prior studies have highlighted the significance of instruction bandwidth and surface-code communication \cite{10.1145/3123939.3123940, 10.1145/3123939.3123949}. The resulting delays depend on bandwidth, link latency, transaction size, and buffering. In particular, syndrome data may arrive in periodic bursts, so queueing delays can arise even when the average data rate is below the link capacity.

Resource allocation introduces additional trade-offs. Assigning more qubits to each control unit can reduce the number of units but increase local serialization, while increasing decoder parallelism can improve throughput at the cost of additional processing resources. Functional partitioning and communication topology further influence these trade-offs \cite{10.1145/3470496.3527417, 10.1145/3579371.3589036, 10.1109/MICRO56248.2022.00079}.

Therefore, an FTQC architecture simulator should support configurable processing and communication resources, explicit data dependencies, and cycle-level timing for both computation and transfer. Modeling these aspects within a common framework enables alternative system organizations to be evaluated under the same workload.

\section{Simulator Design}

The simulator is designed as a framework for constructing and evaluating
different FTQC system architectures rather than as a fixed model of a
particular implementation.
A target system is composed of reusable processing components and
communication channels, which can be hierarchically combined into larger
subsystems.
The workload executed on the system is described separately and mapped
onto the constructed architecture.
The simulation engine then evaluates their interaction at cycle-level
resolution.

\subsection{Framework Organization}

The simulation framework consists of three main elements: Component, SimulationModel, and Runtime. A Component represents an individual processing or communication function and maintains its own internal state. Components exchange information through a common interface consisting of valid, busy, data, and instruction signals. This interface allows processing functions, communication paths, and feedback loops to be represented using interconnected components.

A SimulationModel defines a target system as a named collection of components and their connections. Components are instantiated with configuration parameters, and their input sources are specified through constructor arguments or explicit connection methods. Existing models can also be incorporated into larger systems by combining their components with additional processing and communication functions.

The Runtime executes the components registered in a SimulationModel without requiring knowledge of their internal organization. As illustrated in Fig. \ref{fig:ftqc_simulator_architecture}, component models and the simulation runtime are separated, allowing different system architectures to be constructed and evaluated using the same execution engine.

Architectural parameters, such as the number of qubit-control channels, processing delays, communication bandwidth, and resource configurations, are specified when constructing the model. The workload is defined separately as instruction sequences assigned to the corresponding control components. This organization allows a common workload to be evaluated under different architectural configurations.

\begin{figure}[t]
  \centering
  \includegraphics[width=\columnwidth]{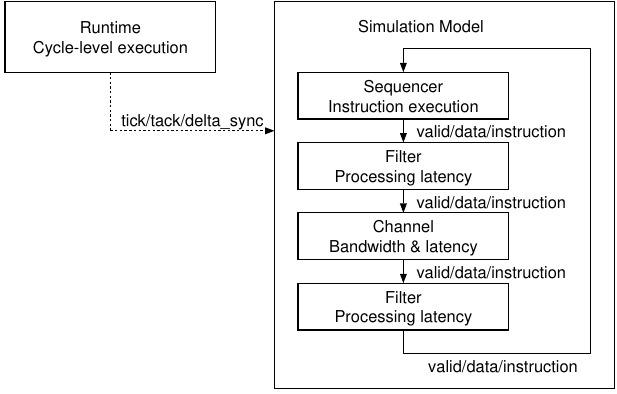}
  \caption{Conceptual organization of the cycle-level simulation framework. Sequencer, Filter, and Channel components exchange signals through a common interface and are executed by a common Runtime. The connections illustrate an example configuration rather than a fixed system architecture.}
  \label{fig:ftqc_simulator_architecture}
\end{figure}

\subsection{Component Timing Models}

The framework defines three basic component types according to their timing behavior: Sequencer, Filter, and Channel. These types provide common abstractions for instruction execution, data processing, and communication, respectively. Their specific behaviors are defined by concrete component implementations.

A \verb|Sequencer| executes a sequence of instructions, each specifying an operation and its duration in simulation cycles. Its basic responsibility is to execute instructions in order and suspend execution when required by synchronization conditions. The specific instruction semantics, including conditional execution and event-driven synchronization, are defined by concrete Sequencer implementations.

A \verb|Filter| represents a processing function that receives input data and produces output data after a processing delay. The delay may be fixed or calculated dynamically based on the input data. Input acceptance and processing concurrency are also determined by the concrete implementation. For example, a Filter may maintain a queue of pending inputs or process incoming data without buffering. This abstraction allows different processing architectures to be modeled without imposing a common throughput or scheduling policy.

A \verb|Channel| represents communication with a configurable transfer capacity. The input data specifies the amount of data to be transferred, and the Channel determines the transfer duration based on this amount and its configured throughput. Data is transferred over the corresponding simulation cycles rather than being delivered after a fixed delay. The handling of concurrent transfer requests, including buffering and queueing, is defined by concrete Channel implementations.

These abstractions separate the common simulation interface from component-specific timing and resource behavior. Different processing and communication models can therefore be combined within the same cycle-level simulation framework.

\subsection{Cycle-Level Execution}

Simulation time advances in discrete cycles with a fixed cycle duration. The Runtime manages component execution using two mechanisms: synchronous state updates and delta-cycle signal propagation.

In each simulation cycle, the Runtime first invokes \verb|tick()| for all registered components to compute their next states based on the current states and inputs. After all components have been evaluated, \verb|tack()| is invoked to commit the computed states. This two-phase update mechanism ensures that state transitions do not depend on the order in which components are evaluated.

After the state updates, the Runtime performs delta-cycle iterations to resolve zero-delay signal propagation. In each iteration, \verb|delta_sync()| is invoked for all components, and the resulting changes are committed simultaneously. The iterations continue until no further changes occur, without advancing simulation time. An iteration limit is provided to detect non-converging feedback loops.

This mechanism allows signal changes to propagate through multiple connected components within a single simulation cycle without introducing artificial cycle delays. Actual processing and communication delays are modeled explicitly by the corresponding components. Thus, the Runtime provides a common execution mechanism that preserves both synchronous state transitions and zero-delay dependencies while allowing individual components to define their own timing behavior.

\subsection{Execution Trace}

The simulator provides cycle-level execution tracing through Value Change Dump (VCD) files. The output signals of registered components, including valid, busy, data, and instruction, are sampled during simulation and can be inspected using waveform viewers such as GTKWave.

These traces allow instruction execution, component synchronization, communication delays, and the propagation of measurement and decoding results to be examined. They are useful for validating the constructed system model and identifying timing dependencies and potential performance bottlenecks.

\section{Case Study}

To demonstrate the capabilities of the proposed simulation framework, an FTQC system model was constructed and its cycle-level execution behavior was evaluated.
The effects of network bandwidth and decoder processing architecture on communication and feedback latency were then evaluated.

\subsection{FTQC System Model and Execution}

An FTQC system model was constructed using the proposed simulation framework,
as illustrated in Fig. \ref{fig:example_system}.
The model consists of multiple qubit-control units connected to
an error decoder and an FTQC runtime through communication channels.
Each qubit-control unit includes components for waveform generation,
qubit operations, measurement acquisition, classification, and data aggregation.
These components represent the timing and data dependencies of FTQC execution
without simulating detailed quantum-state evolution or electrical waveforms.

\begin{figure}[t]
  \centering
  \includegraphics[width=\columnwidth]{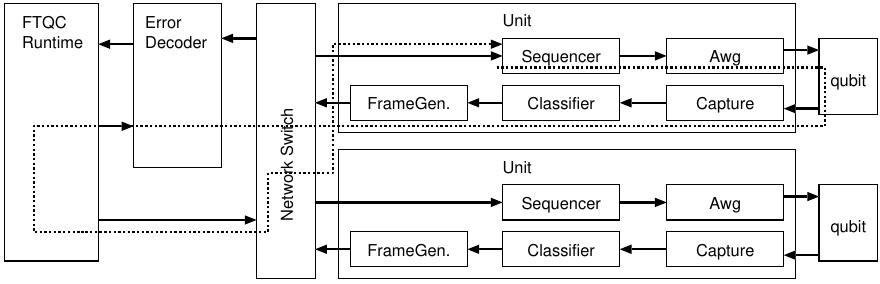}
  \caption{Example FTQC system model constructed using the proposed simulator. Multiple qubit-control units are connected to an error decoder and an FTQC runtime through a network interconnect. Each unit includes a sequencer, waveform generator, capture unit, classifier, and frame generator.}
  \label{fig:example_system}
\end{figure}

The qubit-control and measurement path consists of
\verb|Sequencer|, \verb|AWG|, \verb|Qubit|, \verb|Capture|, and \verb|Classifier| components.
The Sequencer issues control and measurement instructions to the \verb|AWG|.
The \verb|Qubit| model distinguishes between control and measurement operations
and generates dummy measurement data over the duration of the received measurement waveform.
The \verb|Capture| forwards the data after receiving the required number of cycles,
and the \verb|Classifier| produces a binary classification result after a configurable processing delay.
In the current implementation, classification results are generated randomly
to support measurement-dependent control flow.

A \verb|FrameGen.| component collects classification results from multiple \verb|Classifier|s
and waits until all connected sources have provided their results.
It then generates a transfer request specifying the data size in bytes,
rather than constructing the actual measurement payload.
The \verb|NetworkChannel| model maintains a queue of pending transfer requests
and models data serialization according to the configured communication throughput.

The error decoder receives measurement data through the communication channel.
A measurement round is processed after the required amount of data
has been received, with a configurable processing delay.
The number of rounds required to complete decoding is also configurable.
Two decoder models are provided: \verb|SequentialErrorDecoder| processes decoding jobs one
at a time and queues pending jobs,
while \verb|ErrorDecoder| allows concurrent processing without an explicit limit on parallelism.
These models represent different processing-resource organizations rather than specific decoding algorithms.

The workload is described separately as instruction sequences executed by Sequencer components.
Basic instructions specify an operation and its duration in simulation cycles.
Each control channel can execute an independent instruction sequence,
allowing concurrent qubit-control operations with different timing.
In addition to control and measurement operations,
a \verb|CONDITION| instruction supports measurement-dependent execution, such as active reset.

For FTQC feedback synchronization, \verb|FtqcSequencer| provides an \verb|FTQCWAIT| instruction
that suspends execution until an \verb|FTQCVALID| event is received.
The decoder generates \verb|FTQCVALID| when decoding completes for a measurement designated as requiring feedback.
The FTQC runtime forwards the decoder output after a configurable delay.
The correspondence between measurement operations and synchronization points
is explicitly specified by the user through the workload and model configuration.

The constructed system was executed using the common cycle-level runtime.
Fig. \ref{fig:gtkwave_output} shows an example execution trace recorded in VCD format and visualized using GTKWave.
The trace illustrates the propagation of measurement data through the processing components,
followed by error decoding and runtime feedback.
It also shows how qubit-control execution is synchronized with the completion of classical processing.

\begin{figure}[t]
  \centering
  \includegraphics[width=\columnwidth]{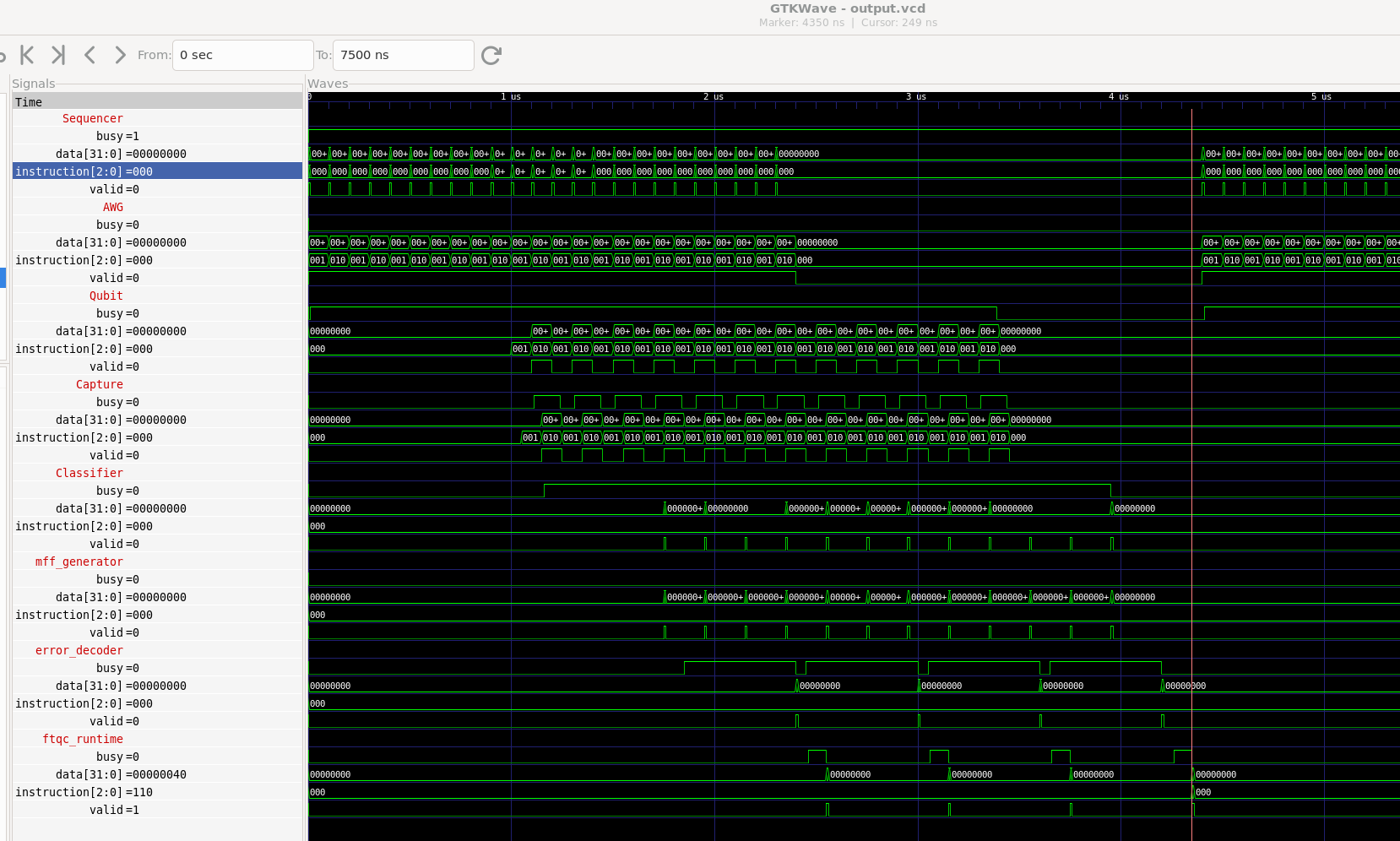}
  \caption{Example cycle-level execution trace of the FTQC system model, visualized using GTKWave. The trace shows the propagation of measurement data through the processing components and the generation of runtime feedback events.}
  \label{fig:gtkwave_output}
\end{figure}

\subsection{Network Bandwidth Evaluation}

Communication bandwidth between components is an important design factor in computer systems, including FTQC systems.
In FTQC, syndrome measurement data must be transferred to classical processing units,
and insufficient network bandwidth can introduce additional latency due to packet queueing.

To evaluate this effect, a \verb|NetworkChannel| model was used to simulate the transfer of 20 packets,
each containing 1,500 bytes, approximately the standard Ethernet MTU.
The packet generation interval was varied to represent different syndrome measurement intervals,
and network bandwidths of 1, 10, and 100 Gbps were evaluated.
The maximum packet output latency was measured for each configuration.
This evaluation assumes a finite burst of periodically generated packets
with fixed sizes and intervals, rather than stochastic or steady-state network traffic.

Fig. \ref{fig:network_bandwidth} shows the simulation results. When the measurement interval is longer than the packet transmission time, the latency remains constant. When the interval becomes shorter, packets accumulate in the queue, and the maximum latency increases linearly as the interval decreases. The transition points are approximately 1,200, 120, and 12 cycles for 1, 10, and 100 Gbps, respectively, assuming a simulation cycle of 10 ns. These values correspond to the serialization times of a 1,500-byte packet at each bandwidth.

The results demonstrate that the required network bandwidth depends on the syndrome measurement interval. The simulator enables communication bottlenecks to be identified by evaluating packet generation rates and network bandwidth together, supporting the exploration of communication architectures for FTQC systems.

\begin{figure}[t]
  \centering
  \includegraphics[width=.8\columnwidth]{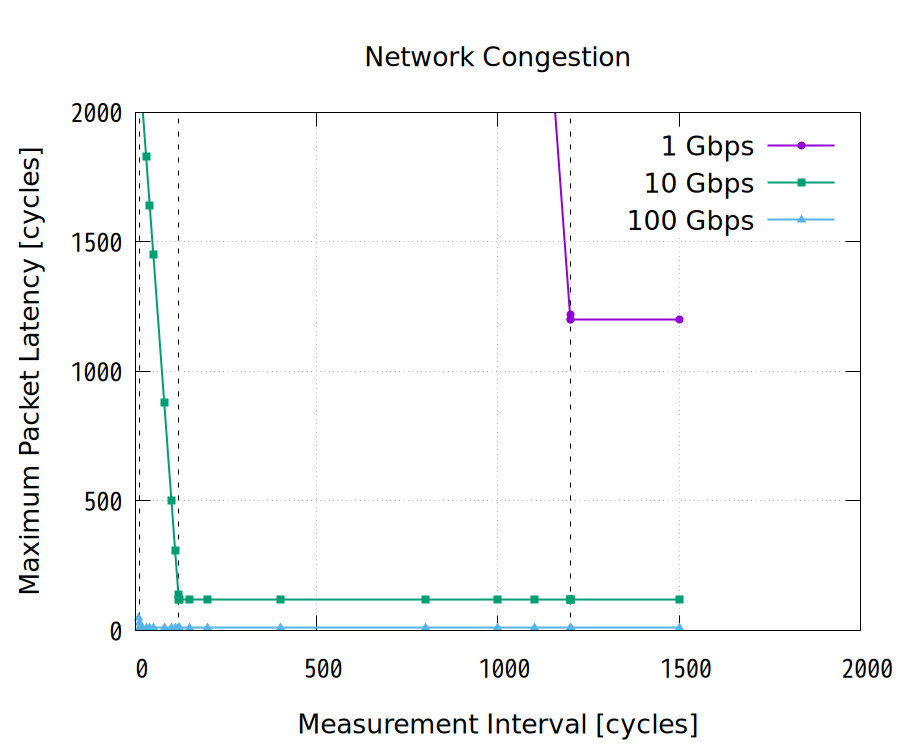}
  \caption{Maximum packet output latency versus syndrome measurement interval for different network bandwidths. Each configuration transmits 20 packets of 1,500 bytes. Dashed lines indicate packet serialization times. The vertical axis is limited to 2,000 cycles.}
  \label{fig:network_bandwidth}
\end{figure}

\subsection{Measurement and Decoder Latency}

In FTQC systems, feedback latency directly affects program execution time
when qubit-control operations must wait for classical processing results.
Reducing decoder processing latency can shorten this waiting time.
However, the benefit also depends on the syndrome measurement interval and the decoder's processing throughput.
Since higher decoder performance may require additional hardware resources,
these factors should be evaluated together at the system level.

A simplified FTQC workload with repeated syndrome measurements was used for this evaluation.
After repeated syndrome measurements,
the sequencer executes an \verb|FTQCWAIT| instruction and waits for the corresponding \verb|FTQCVALID| event.
The feedback latency was measured as the number of simulation cycles between these events.
The syndrome measurement interval was varied from 10 to 100 cycles,
and the decoder processing delay was varied from 10 to 400 cycles, while other processing delays were kept constant.
A simulation cycle of 10 ns was assumed.
These parameters were selected to explore architectural behavior rather than
to reproduce the timing of a specific quantum computing system.

Two decoder architectures were compared. The sequential decoder processes decoding jobs one at a time and queues incoming jobs when the decoder is busy. In contrast, the parallel decoder allows multiple decoding jobs to be processed concurrently. Both architectures were evaluated under identical timing conditions.

Fig. \ref{fig:feedback_latency} shows the resulting feedback latency. For the sequential decoder, shown in Fig. \ref{fig:feedback_latency}(a), the latency increases significantly when the syndrome measurement interval is short and the decoder processing delay is large. This behavior results from the accumulation of pending decoding jobs when syndrome data is generated faster than it can be processed. Consequently, the feedback latency can become much longer than the processing delay of an individual decoding job.

In contrast, the parallel decoder in Fig. \ref{fig:feedback_latency}(b) exhibits substantially lower feedback latency, with relatively little dependence on the syndrome measurement interval. Since multiple jobs can be processed concurrently, the accumulation of pending decoding jobs is avoided in this model, and the feedback latency is primarily determined by the decoder processing delay.

These results demonstrate that decoder processing latency alone is insufficient to characterize system-level feedback performance. Syndrome generation rate, decoding throughput, and processing parallelism must also be considered. The proposed simulator enables these architectural trade-offs to be evaluated under different timing conditions, providing a basis for determining suitable decoder configurations.

\begin{figure}[t]
  \centering
  \includegraphics[width=\columnwidth]{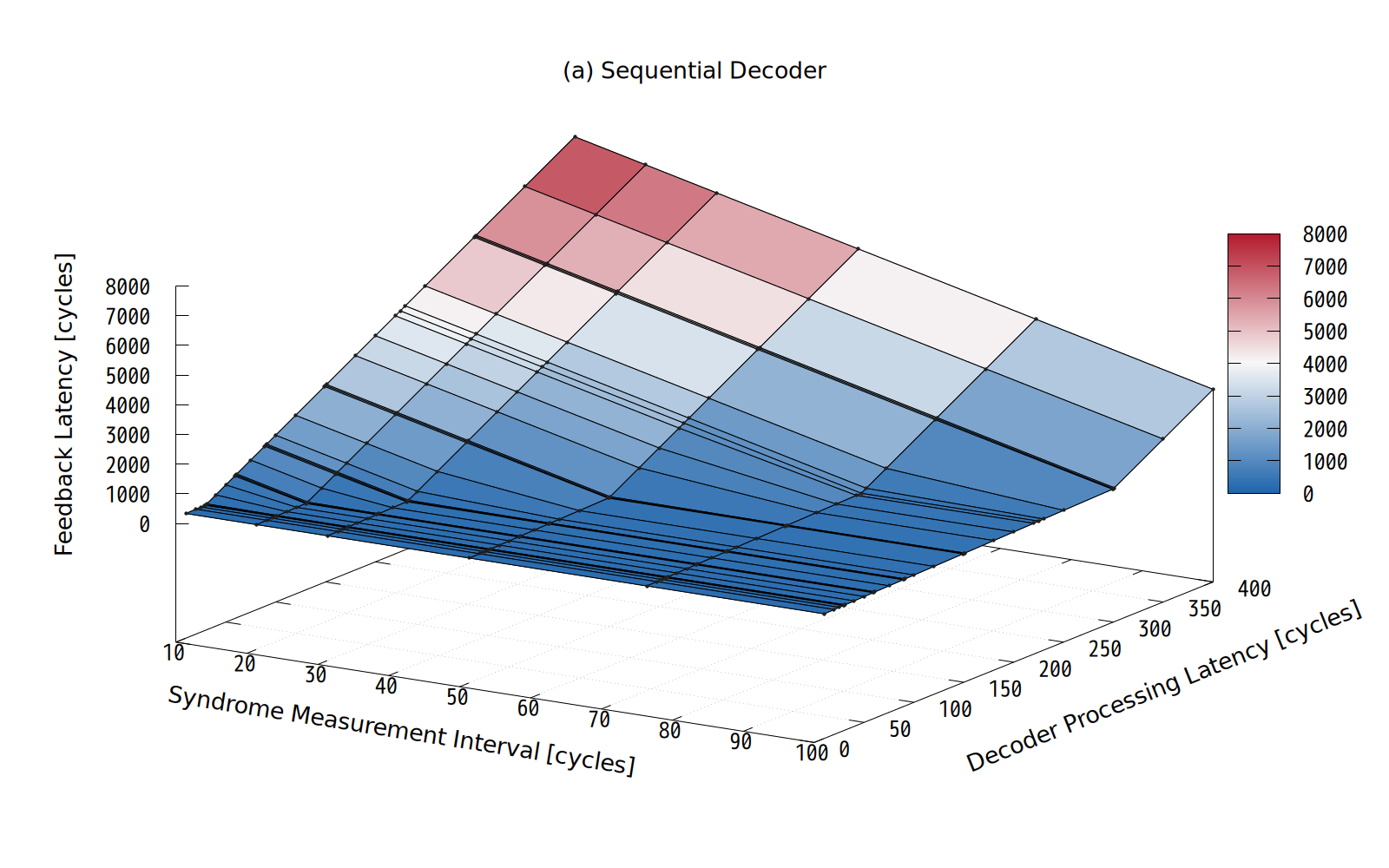}
  \par\vspace{2mm}
  \includegraphics[width=\columnwidth]{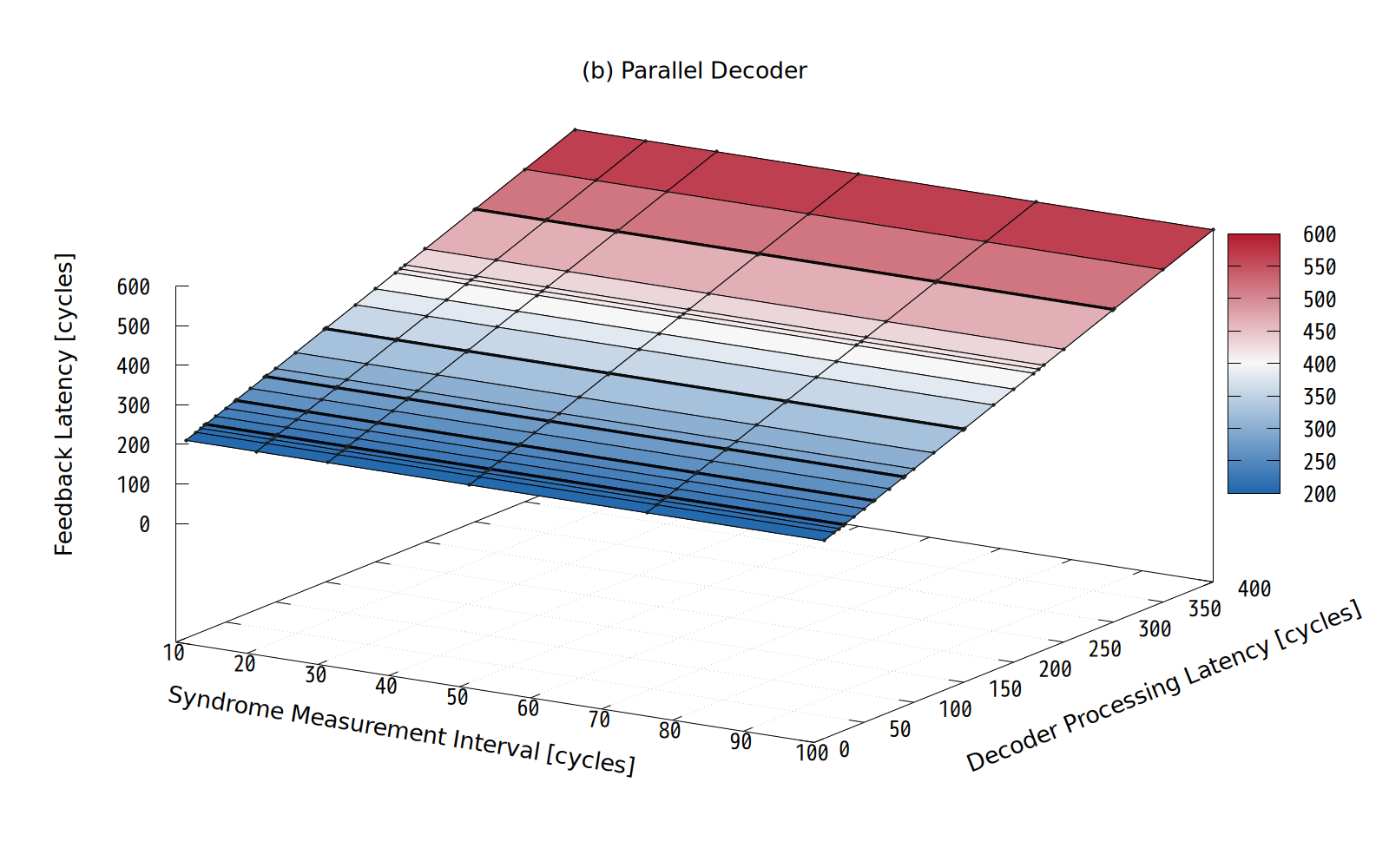}
  \caption{Impact of syndrome measurement interval and decoder processing latency on FTQC feedback latency: (a) sequential decoder and (b) parallel decoder. Note the different vertical-axis scales.}
  \label{fig:feedback_latency}
\end{figure}

\section{Discussion}

The case studies demonstrate the importance of considering communication and processing performance together
when exploring FTQC architectures.
The network evaluation shows that insufficient bandwidth causes packet queueing when syndrome data
is generated faster than it can be transferred.
Similarly, the decoder evaluation shows that feedback latency depends
not only on the processing time of an individual decoding job but also on decoding throughput and parallelism.
The proposed simulator enables these architectural factors
to be evaluated within a common cycle-level framework by changing component configurations and timing parameters.

The current evaluations use simplified workloads and abstract timing models.
The network evaluation assumes a finite sequence of periodically generated packets,
while the decoder evaluation does not model a specific decoding algorithm or its hardware implementation.
Therefore, the results demonstrate the simulator's capabilities for architecture exploration
rather than predicting the performance of a specific FTQC system.
Furthermore, the current implementation supports repeated syndrome measurement,
decoding, and runtime feedback, but does not yet model the execution of a complete FTQC program.

Full FTQC program execution requires additional mechanisms,
including configuration of the decoder with a detector error model (DEM) by the FTQC runtime
and specification of the behavior of Sequencers and the FTQC runtime according to the program.
The timing of instruction loading into Sequencers, including its latency and throughput,
must also be evaluated. Future work also includes incorporating more realistic workloads
and implementation-derived timing and resource models.

Nevertheless, the proposed framework establishes a foundation for full-system architectural simulation of FTQC systems, analogous to architectural simulators for classical computers.
Further development will enable systematic exploration of architectural trade-offs across control,
communication, and processing resources.

\section{Conclusion}

This paper presented a cycle-level simulator for FTQC architecture exploration.
The simulator models control, processing, and communication functions
using reusable components with configurable timing behavior.
It also supports runtime feedback synchronization.

The case studies demonstrated that the simulator captures packet queueing behavior
under different network bandwidths and the relationship among syndrome measurement intervals,
decoder processing delays, and feedback latency for different decoder architectures.
These results demonstrate the usefulness of the proposed framework for exploring FTQC architectural trade-offs.
Future work includes extending the framework to full FTQC program execution
and incorporating implementation-derived timing and resource models.

\section*{Content Generated by AI}

ChatGPT (OpenAI) was used to assist in drafting and revising text throughout the manuscript, including the Abstract and Sections I--VI. Its use was limited to improving wording, organization, and clarity. All technical concepts, system design, implementation, and experimental results were provided and verified by the authors. The authors take full responsibility for the final manuscript.

\clearpage

\bibliographystyle{IEEEtran}
\bibliography{bibliography}

\end{document}